\documentclass{aa}
\let\linenumbers\relax
\usepackage{graphicx}
\usepackage{txfonts}
\usepackage{amsmath,amssymb}
\usepackage{booktabs}
\usepackage[colorlinks=true,linkcolor=blue,citecolor=blue,urlcolor=blue]{hyperref}
\usepackage{xcolor}
\newcommand{\chg}[1]{#1}  
\definecolor{lila}{rgb}{0.5,0,0.8}
\newcommand{\chgnew}[1]{#1}  

\newcommand{\T}{^{\mathsf{T}}}
\newcommand{\vect}[1]{\boldsymbol{#1}}
\newcommand{\dchi}{\Delta\chi^2}
\newcommand{\tls}{\texttt{TLS}}
\newcommand{\wotan}{\texttt{wotan}}

\begin{document}

\title{Transit Least Squares 2.0 with simultaneous GP detrending}
\subtitle{A fast and sensitive transit search}

\author{Michael Hippke\inst{1}
  \and Ren\'e Heller\inst{2}}

\institute{Sonneberg Observatory, Sternwartestr. 32, 96515 Sonneberg, Germany\\
  \email{michael@hippke.org}
  \and Max-Planck-Institut f\"ur Sonnensystemforschung, Justus-von-Liebig-Weg 3, 37077 G\"ottingen, Germany\\
  \email{heller@mps.mpg.de}}

\date{Received ; accepted }

\abstract
{\chgnew{Transit searches} in stellar light curves are limited by stellar variability.
\chgnew{Detrending filters applied before the search absorb} part of the transit signal.
Jointly modelling the variability and the transit avoids this loss, but has been considered too expensive for routine use.}
{\chg{Our goal is} a transit search that marginalises over stellar variability as fast as a conventional search on CPUs and GPUs, \chgnew{benchmarked} against existing algorithms.}
{We model the light curve as a Gaussian process (GP) baseline, a limb-darkened transit of free depth, and white noise, and evaluate the likelihood-ratio periodogram with the GP integrated out.
\chgnew{With} \texttt{celerite}-type kernels, we whiten data and templates in $\mathcal{O}(N)$ operations, derive the \chgnew{post-transit} contribution of each transit \chg{from an explicit formula}, and combine single events \chg{on the period and duration grids of} Transit Least Squares (\tls).
We \chgnew{use the} simulated PLATO light curves of Talens et al. (2026).}
{\tls\ 2.0 with simultaneous GP detrending recovers 62.7\% of the 4000 injected planets \chg{(of 0.5--2 Earth radii, many of them too shallow to be found even without stellar variability)}, \chgnew{outperforming every single-configuration method, matching the six-window union of CETRA (62.6\%), and approaching the} unpublished \texttt{umbra} \chgnew{union} (65.5\%).
Our algorithm is also the fastest tested\chg{.}
\chgnew{A} two-year, 25\,s PLATO light curve ($2.5\times10^6$ points) takes \chg{81\,s} on one CPU core, \chg{13\,s} on 16 cores, and \chgnew{about 2.5\,s} on a consumer GPU, compared to 12\,min for CETRA\chgnew{, 13\,min for \texttt{BLS}, 2\,h for \texttt{umbra}, and years for \texttt{nuance}}.
\chgnew{The first year of the first PLATO long-pointing field can thus be searched in less than a day on one consumer GPU.}}
{Marginalising over stellar variability during a transit search is no longer computationally prohibitive.
\chgnew{Both CPU and GPU implementations are released in \tls\ 2.0.}}

\keywords{methods: data analysis -- methods: statistical -- planets and satellites: detection -- techniques: photometric}

\maketitle

\section{Introduction}\label{sec:intro}

Transit searches are limited by stellar variability and instrumental systematics.
Starspots, granulation, and instrumental drifts vary on timescales from hours to months, with amplitudes that can exceed the transit of a small planet by orders of magnitude.
At the same time, upcoming missions such as PLATO will deliver light curves \chgnew{with hundreds of thousands of data points} for hundreds of thousands of stars, making the computational cost of a search as critical as its sensitivity.

To manage this cost, standard pipelines \chg{first} remove the variability with a detrending filter, such as a sliding biweight, a spline, or a Gaussian process (GP), many of which are collected in the \wotan\ package \citep{Hippke2019wotan}.
\chg{They then} search the flattened light curve for periodic transits using box least squares \citep[BLS\chg{,}][]{Kovacs2002,Ofir2014}\chg{,} Transit Least Squares \citep[\tls\chg{,}][]{Hippke2019tls}, which uses a limb-darkened transit template, \chg{or the GPU code CETRA \citep{Smith2025}.
A detrending filter fits a trend to all data points, including those in transit.
It cannot tell the dip of a transit from a dip in stellar brightness, so it partly follows the transit and removes part of its depth, the more so} the more flexible it must be to track the variability.
This signal loss is worst for long transits and rapid rotators, whose transit durations approach the variability timescale.
Searches of active stars therefore resort to specialised local filters, such as a sliding transit-shaped notch \citep{Rizzuto2017}, or combine searches across multiple filter windows \citep{Hippke2019wotan,Talens2026}.

Modelling the variability and the transit simultaneously avoids this loss, and has been explored in several frameworks.
Early pipelines whitened the light curve with wavelet or correlated-noise filters before matched filtering \citep{Jenkins2002,Aigrain2004,Jenkins2010}, or fitted autoregressive models \citep[ARPS\chg{,}][]{Caceres2019}, Fourier-space GPs \citep{Robnik2020}, or Gaussianised noise \citep{Robnik2021}.
Closer to our approach, \citet{Berta2012} and \citet{ForemanMackey2015} evaluated single transits while marginalising over linear models of stellar and instrumental trends, and then combined those single events into periodic candidates.
Despite its appeal, simultaneous modelling has not become standard practice for two main reasons\chg{.
In early tests, it} was found to be several times slower with little or no sensitivity gain \citep[][see also \citealt{Taaki2020,Taaki2025}]{Kovacs2016}, and dense GPs scale with the number of data points as $\mathcal{O}(N^2)$ to $\mathcal{O}(N^3)$.

The closest predecessor to our work is \texttt{nuance} \citep{Garcia2024}, which \chg{pioneered modelling} stellar variability with a GP during the transit search.
On simulated light curves and TESS observations of rapidly rotating M dwarfs, \texttt{nuance} outperformed five detrending methods followed by BLS\chg{, which demonstrated the sensitivity gain of a simultaneous search.
This gain came at a computational cost one to two orders of magnitude above that of conventional detrending with BLS, even with GPU acceleration in JAX, which its authors identified as the main obstacle to routine use.}
Recently, \citet{Talens2026} \chg{carried out a careful comparison of} \texttt{nuance}\chg{,} the GPU code CETRA \citep{Smith2025}\chg{, which made transit searches fast enough for the data volume of PLATO,} and the CPU code \texttt{umbra} on simulated two-year PLATO light curves.
\chg{\texttt{nuance}} recovered the most injected planets of any single configuration (61.2\%), \chg{and} CETRA and \texttt{umbra} matched its sensitivity when combining searches over six filter windows.
\chg{With about 280\,min per light curve on four CPU cores for \texttt{nuance}, even on binned data and restricted to periods above 5\,d, compared to 60\,s on a GPU for CETRA, \citet{Talens2026} recommended} simultaneous GP searches only for hot, rapidly rotating stars.

In this paper, we introduce \tls\ 2.0, which accelerates the standard \tls\ search by a factor of \chg{about 40 on one CPU core and 90 on eight cores,} and adds a simultaneous GP transit search that is fast enough for routine use.
By representing celerite-type GP kernels in state-space form \citep{Hartikainen2010,Kelly2014,ForemanMackey2017}, \chg{the light curve can be whitened with} a Kalman filter \citep{Kalman1960}\chg{.
This algorithm goes through the data in time order, predicts each point from all earlier ones under the GP model, and keeps the normalised prediction errors.
These errors are the data whitened with respect to the GP, that is, transformed so that their noise is white, and they are obtained} in $\mathcal{O}(N)$ operations.
\chg{Whereas} \texttt{nuance} solves the full GP system for every trial transit in $\mathcal{O}(N^2)$ total time, we derive the post-transit contribution of each single transit \chg{from an explicit formula, which is precomputed in a single sweep backwards through the light curve.
As a result}, evaluating a single transit requires only its in-transit points, and marginalising over the GP costs about as much as a white-noise \tls\ 2.0 search (Sect.~\ref{sec:method}).
\chg{The variability model is fitted directly to each light curve, so} the search requires no choice of detrending filter or window length.
\chg{In the following, \tls\ 2.0 denotes the standard search of a light curve that is dominated by white noise or has been detrended beforehand, for example with a sliding biweight filter from \wotan.
\tls\ 2.0+GP denotes the new search with simultaneous GP detrending (the subpackage \texttt{transitleastsquares.gp}), which is applied to the light curve without prior detrending.}
We benchmark the sensitivity of our implementations on the public PLATO benchmark of \citet{Talens2026} (Sect.~\ref{sec:sensitivity}), and measure their runtime from one month to two years of PLATO data against \tls\ \chg{1.32}, BLS, \texttt{nuance}, \chgnew{\texttt{umbra},} and CETRA (Sect.~\ref{sec:speed}).
The application to young and active stars will be presented in a companion paper.

\section{Method}\label{sec:method}

\subsection{Model and statistic}

\begin{figure*}
  \centering
  \includegraphics[width=\textwidth]{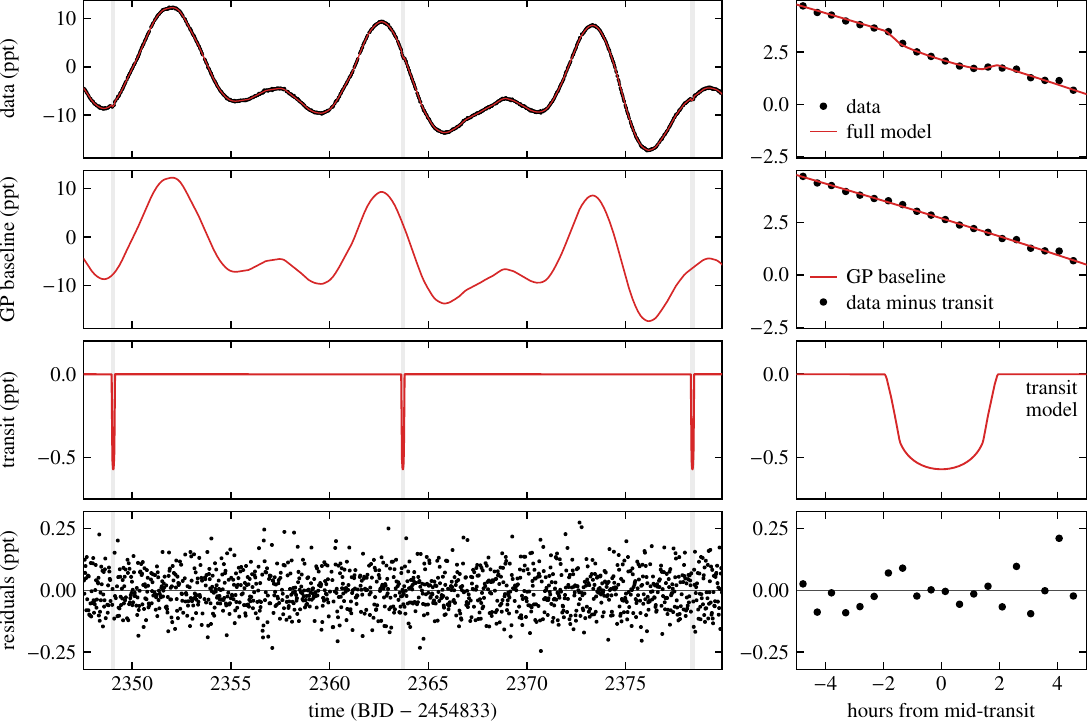}
  \caption{Decomposition of the K2 light curve of the Praesepe cluster member K2-101 \citep[EVEREST photometry, Campaign 5\chg{,}][]{Mann2017} into the components of the joint model of Eq.~(\ref{eq:model})\chg{, namely} a GP baseline for the stellar variability ($\pm25$\,ppt at a rotation period of $\approx11$\,d), the transit of K2-101\,b ($P=14.67$\,d, duration $3.3$\,h), and the residuals.
\chg{The left panels show} three consecutive transits (shaded)\chg{, and the right panels} the middle transit, the only one of the three with complete data coverage, within $\pm$5\,h.
\chg{The top row shows the} data \chg{(black) and the full model (red)}\chg{.
The second} row \chg{shows} the GP baseline (posterior mean, conditioned on the data minus the transit), which passes smoothly beneath the transit\chg{.
The third} row \chg{shows} the transit model with its maximum-likelihood depth of 0.57\,ppt (fitting the same GP first and searching the flattened light curve afterwards recovers only 0.28\,ppt, as the baseline absorbs half of the transit)\chg{.
The bottom row shows the residuals (}data minus model\chg{), with} no trace of the signal.
The decomposition is shown for illustration only\chg{.
The} search does not fit or subtract the baseline, but evaluates the likelihood ratio of Eq.~(\ref{eq:dchi2}) with the GP integrated out.}
  \label{fig:joint}
\end{figure*}

\chg{In the following, bold lower-case letters denote vectors and bold capitals denote matrices.}
We write the light curve $\vect{y}$ (relative flux minus one) as
\begin{equation}
  \vect{y} = \vect{b} + \delta\,\vect{s} + \vect{\epsilon},
  \label{eq:model}
\end{equation}
where $\vect{b}$ is the stellar and instrumental baseline, modelled as a Gaussian process (GP)\chg{,} and $\vect{s}$ is a limb-darkened transit template of unit depth for a trial period $P$, epoch $T_0$, and duration $D$\chg{.
Moreover, $\delta$ is the transit depth and} $\vect{\epsilon}$ is white noise (for an illustration of this decomposition, see Fig.~\ref{fig:joint}).
With the GP integrated out, the data minus the transit are Gaussian with covariance $\vect{C}$, the sum of the GP covariance and the white noise.
The depth enters linearly, so the best depth and the improvement of $\chi^2$ over the model without transit \chg{are given directly, without a numerical fit, by}
\begin{equation}
  \hat\delta = \frac{\vect{s}\T\vect{C}^{-1}\vect{y}}{\vect{s}\T\vect{C}^{-1}\vect{s}}, \qquad
  \dchi = \frac{\left(\vect{s}\T\vect{C}^{-1}\vect{y}\right)^2}{\vect{s}\T\vect{C}^{-1}\vect{s}},
  \label{eq:dchi2}
\end{equation}
with the depth uncertainty $\sigma_\delta = (\vect{s}\T\vect{C}^{-1}\vect{s})^{-1/2}$.
For white noise alone, Eq.~(\ref{eq:dchi2}) is the weighted least-squares statistic that \tls\ evaluates on a detrended light curve.

The statistic correlates the data with the filter $\vect{C}^{-1}\vect{s}$ rather than with the template itself.
This filter has the shape of the transit plus positive side lobes before and after it, with which it subtracts the local baseline as predicted by the GP.
The marginalisation thus contains a transit-aware detrending.
Detrending first, in contrast, fits the baseline to the data including the transit and absorbs part of it, so that both the depth and $\dchi$ are biased low (Fig.~\ref{fig:joint}).

As in \tls, the $\dchi$ periodogram is converted into the signal detection efficiency (SDE) after subtracting a running median from the spectrum \citep{Hippke2019tls}.
Optionally, the code also returns the Bayes factor for a half-normal depth prior.
In injection tests on K2 light curves of active stars, which we will present separately, the SDE separated planets from false alarms better than both $\dchi$ and the Bayes factor, presumably because it normalises each light curve by its own spectrum of noise peaks and thereby absorbs imperfections of the noise model.

\subsection{Fast evaluation}\label{sec:statespace}

For a dense covariance matrix, Eq.~(\ref{eq:dchi2}) costs $\mathcal{O}(N^2)$ to $\mathcal{O}(N^3)$ operations for $N$ data points, for every trial transit.

\chg{To avoid this cost, we} use GP kernels with a state-space representation \citep{Hartikainen2010,ForemanMackey2017}\chg{, that is, a} constant offset, damped harmonic oscillators, and, as an alternative baseline, the integrated Wiener process\chg{ (a random walk integrated twice, which gives a smooth curve)}, whose posterior mean is a cubic smoothing spline.
For rotating stars, the default is the rotation kernel of \texttt{celerite2} \chgnew{\citep{ForemanMackey2018}}\chg{, which consists of} two oscillators at the rotation period and half of it plus a non-periodic term for slower changes (Appendix~\ref{app:kernel}).
A Kalman filter \citep{Kalman1960} then whitens any vector with respect to $\vect{C}$ in $\mathcal{O}(N)$ operations, and both scalar products of Eq.~(\ref{eq:dchi2}) become products of whitened vectors.

\chg{We then} evaluate single transits on a grid of epochs and durations.
Before a single transit, its whitened template is zero\chg{.
After it}, the filter only propagates the state at the end of the transit.
The contribution of all later points therefore follows \chg{from an explicit formula, which is precomputed for all transit end points in one sweep backwards through the light curve, from the last data point to the first} (Appendix~\ref{app:tails})\chg{.
A} single transit \chg{thus} costs only as much as its in-transit points.

\chg{The} periodic signals are built from \chg{these} single transits, as in \citet{ForemanMackey2015} and \citet{Garcia2024}.
With $a_j = \vect{s}_j\T\vect{C}^{-1}\vect{y}$ and $b_j = \vect{s}_j\T\vect{C}^{-1}\vect{s}_j$ for the transit $j$ at $T_0 + jP$,
\begin{equation}
  \dchi(P, T_0, D) = \frac{\left(\sum_j a_j\right)^2}{\sum_j b_j},
  \label{eq:fold}
\end{equation}
which neglects the correlation between different transits\chg{.
This approximation} is exact when they are further apart than the correlation time of the filter.
The trial periods and durations are those of \tls\chg{, and} the epoch step is $\max(\Delta t/4, D/10)$ for cadence $\Delta t$, which recovered the same injected transits on K2 data as the finer step $\Delta t/4$.

\subsection{Hyperparameters and flares}\label{sec:fit}

We fit the GP hyperparameters \chg{(for the default rotation kernel, the rotation period, two quality factors, the variance ratio of the two periodic terms, the overall amplitude, the variance and timescale of the non-periodic term, and a white-noise jitter, see Appendix~\ref{app:kernel})} once per light curve by maximising the marginal likelihood, starting from the Lomb--Scargle period\chg{, and we bound the parameters to plausible ranges to prevent degenerate solutions.
Each likelihood evaluation via the Kalman filter costs only $\mathcal{O}(N)$ operations.
We maximise the likelihood with a bounded quasi-Newton method that uses the exact gradient of the likelihood.
This gradient follows from a second pass backwards in time, the Rauch--Tung--Striebel smoother \citep{Rauch1965}, which improves the estimate of the GP state at each time by using the later data as well.
Fisher's identity expresses the gradient through these smoothed states, so that the gradient costs only two to three likelihood evaluations.
The fit converges in about 60 evaluations per light curve, compared with about 2000 for a derivative-free optimiser that uses only likelihood values, such as the Nelder--Mead simplex \citep{NelderMead1965}, and it reaches equal or higher likelihoods in most cases.}
For cadences shorter than 5\,min, we accelerate this fit by binning the light curve to 10\,min (70 times shorter than the 0.5\,d minimum kernel timescale), while always running the transit search on the unbinned data.
Even deliberate binning of K2 data to 1\,h during the fit changed the recovery of 400 injected planets negligibly (+2/$-$5 planets), whereas 2\,h bins lost 13 planets.
To remove stellar flares without affecting transits, we clip only positive outliers iteratively\chg{.
After} fitting the baseline, we discard points more than four robust standard deviations above the trend of the retained points and repeat the fit from the previous solution until no further points are clipped.

\chg{The hyperparameters are fitted to the full light curve, so} any transits are included in the noise fit.
Shallow transits have no measurable effect on the hyperparameters, whereas deep transits inflate the GP amplitude slightly, making the search conservative.
Restarting the \chg{fit from several} initial points finds a higher mode of the multimodal likelihood in about a quarter of the light curves, but did not increase planet recovery in our injection tests\chg{.
A} single start is therefore the default.

\subsection{Algorithmic acceleration in \tls\ 2.0}\label{sec:tls2}

Our marginalised search results in \tls\ 2.0, which shares the public interface of version \chg{1.32 (the last release on PyPI)} but runs \chgnew{about 88} times faster on eight CPU cores and 41 times faster on a single core across a \chgnew{mixed} benchmark of K2, TESS, \chg{Kepler}, and simulated PLATO light curves.
\chgnew{On eight cores, the} largest speedup in \tls\ 2.0 (a factor of about 8.7) comes from exact algorithmic improvements.
\chg{The most important one concerns the phase fold.
For each trial period, \tls\ 1.32 computes the orbital phase of every data point and sorts all $N$ phases, at a cost of $\mathcal{O}(N\log N)$ operations for each of the $10^4$ to $10^5$ trial periods.
\tls\ 2.0 avoids this sort in three ways.
For long periods, $P \geq T/3$ for a time span $T$, the data cover at most three orbits.
Within each orbit the phases are already in ascending order, because the times are, so that the fold only merges at most three sorted runs in linear time, much like merging three sorted decks of cards.
For example, daily data points at $t = 0, 1, \ldots, 9$\,d folded at $P = 4$\,d have the phases $(0, \frac14, \frac12, \frac34)$, $(0, \frac14, \frac12, \frac34)$, and $(0, \frac14)$.
For shorter periods, the phases are spread almost uniformly over the interval from 0 to 1, so that a bucket sort orders them in $\mathcal{O}(N)$ operations.
On regular cadence grids, $t_k = t_0 + k\,\Delta t$, the phase of point $k$ is $k\,\Delta t/P$ modulo one (plus a constant).
By the three-distance theorem, the point that follows point $k$ in phase order is then always $k+a$, $k-b$, or $k+a-b$, with two integers $a$ and $b$ that are fixed for each trial period.
For $\Delta t/P = 0.3$ and ten points, for instance, the phases are 0, 0.3, 0.6, 0.9, 0.2, 0.5, 0.8, 0.1, 0.4, and 0.7, and their order, the points 0, 7, 4, 1, 8, 5, 2, 9, 6, and 3, advances only in steps of $+7$ and $-3$.
The phase order is thus read off without any sorting.}
Refining the mid-transit time now evaluates each trial epoch as a cyclic rotation of the ordered data via prefix sums, reducing the cost per epoch from $\mathcal{O}(N\log N)$ to the number of in-transit points.
Prefix sums also make template correlations independent of the template width\chg{.
In addition, an upper limit on the $\dchi$ of each trial phase, which follows cheaply from the Cauchy--Schwarz inequality, lets the search skip all trial phases whose limit is below the best $\chi^2$ improvement found so far.}

A further factor of 4.7 comes from two approximations that were admitted only after paired injection-recovery tests showed identical detections at all SDE thresholds\chg{.
Limb-darkened} templates are represented as piecewise-linear splines with about 15 knots, \chg{which are} correlated with the data via summation by parts on the double prefix sum, and trial phases are screened on a coarse grid before local refinement.
Finally, \chgnew{on multiple cores,} passing the light curve once to persistent worker processes rather than serialising it for every trial period yields a factor of \chgnew{about} 1.6 and eliminates per-call overhead on short light curves, while compiled kernels, contiguous memory layouts, and allocation-free inner loops contribute a factor of \chgnew{about} 1.35\chgnew{, combining to the eight-core speedup of about 88}.
The marginalised GP search adopts the period and duration grids, SDE statistic, and input handling of \tls\ 2.0, paired with dedicated state-space kernels.

\subsection{CPU implementation}\label{sec:cost}

We implement the marginalised search in Python using NumPy \chgnew{\citep{Harris2020}} and numba \citep{Lam2015} as the subpackage \texttt{transitleastsquares.gp}, leaving the standard white-noise \tls\ search unchanged.
\chg{The standard search, called as before with \texttt{transitleastsquares(t, y, dy).power()}, contains all the accelerations of Sect.~\ref{sec:tls2}.
It remains the method of choice for light curves that are dominated by white noise or have been detrended beforehand.
The subpackage is needed only to model the stellar variability during the search, but it also works on quiet stars.
On synthetic light curves with white noise only, it found the same planets as the standard search, with nearly the same SDE.}
A single function call executes the hyperparameter fit, iterative flare clipping, and periodogram search, returning the SDE spectrum, the best-fitting transit parameters, and the GP baseline.
All stages are parallelised across CPU threads\chg{, namely} the period fold across trial periods, the single-transit evaluations across blocks of trial epochs, and the Kalman recursions across time segments.
In multi-threaded runs, each segment is first filtered as a function of its unknown initial state, the segments are joined sequentially, and each segment is filtered again from its resolved initial state \citep{Sarkka2021}.
\chg{This two-pass recursion is exact up to floating-point rounding, but it requires about 1.5 times the arithmetic of the ordinary filter and therefore pays off only with several cores.
On a single core, we run the ordinary filter once from the first to the last data point.}

\subsection{GPU implementation}\label{sec:gpu}

The GPU implementation executes the same algorithms via CUDA kernels compiled with \texttt{numba-cuda} \citep{Lam2015}, which bundles the required CUDA libraries as Python packages and thus requires only an NVIDIA driver.
On the GPU, the hyperparameter fit, Kalman passes, and baseline calculation run in double precision by dividing the light curve into segments of 64--128 points, filtering each segment in a separate thread, and joining the segment states on the CPU.
For the gradient fit, the likelihood and the states at the segment boundaries are computed in double precision, while the smoother kernels that accumulate the gradient run in single precision\chg{.
The} gradient then differs by about $10^{-6}$ of its largest component, and the fitted likelihood agrees with the double-precision fit to within 0.005.
The single-transit evaluations and period fold, which dominate the arithmetic, run in single precision, while keeping intra-transit time differences, fold offsets, and the final statistics of the best candidate in double precision.

\chg{The CPU and GPU implementations share the same algorithms, so} their results agree to within single-precision rounding.
\chg{The CPU period fold likewise sums the single-transit values in single precision, in vectorised loops.
Compared with double-precision sums, this changes the SDE by at most $3\times10^{-5}$ on 84 synthetic PLATO light curves with transits injected near the detection threshold, without changing any best period or detection.}
Across synthetic and space-based light curves with and without injected planets, the CPU and GPU periodograms agree to a median SDE difference of $\sim10^{-5}$ (at most $0.02$ at the injected period) and recover the exact same planets.
In rare cases where the multimodal hyperparameter fit converges to a different local optimum of the marginal likelihood, the resulting SDE can differ by more than unity.

\section{Sensitivity}\label{sec:sensitivity}\label{sec:talens}

Upcoming space missions such as PLATO \chgnew{\citep{Rauer2025}} represent the primary application for a fast, transit-preserving search, as they will deliver multi-year light curves for hundreds of thousands of stars in which small planets must be separated from stellar variability and instrumental drifts.
To evaluate our method under realistic mission conditions, we adopt the public PLATO benchmark of \citet{Talens2026,Talens2026data}, who compared light-curve filters and three search algorithms \chg{(}CETRA \citep{Smith2025}, \texttt{umbra}, and \texttt{nuance} \citep{Garcia2024}\chg{)} on 2000 simulated two-year PLATO light curves\chgnew{, generated with PSLS \citep{Samadi2019} and \texttt{pyspot} \citep{TalensAigrain2025},} containing photon noise, granulation, solar-like oscillations, starspots, and instrumental systematics.
\chg{The stars are F, G, and K dwarfs from the PLATO Input Catalogue with effective temperatures of 4600--6300\,K and $V = 8$--$11$\,mag.
Their variability is modest compared with that of young stars.
After the removal of a fourth-order polynomial per quarter and smoothing over 12\,h, the brightness varies by 0.07--0.7\,ppt within a quarter (5--95\% range, for the 10th to 90th percentile of the stars, with a median of 0.3\,ppt), about a hundred times less than for K2-101 in Fig.~\ref{fig:joint}.
The variability is nonetheless comparable to or larger than the transit depths of the injected planets, 7--430\,ppm, by up to a factor of 100.
The noise over 1\,h is 24--45\,ppm.}
Each light curve was injected with a planet of radius $0.5$--$2\,R_\oplus$ in two separate ensembles\chg{, namely} an inner sample ($P = 0.8$--$300$\,d, with at least three transits) and an outer sample ($P = 113$--$700$\,d, with one to three transits), yielding 4000 test cases in total.
\chg{Many of these planets are too small to be found.
Even in light curves without any stellar variability, \texttt{nuance} recovers only 78.3\% of them \citep[][Appendix~A]{Talens2026}.}

Following the protocol of \citet{Talens2026}, we inject both planet samples into the public 600\,s cadence planet-free light curves using \texttt{batman} \citep{Kreidberg2015} with the catalogue nonlinear limb-darkening coefficients integrated over the exposures.
We then search each light curve with our marginalised GP method (\tls\ 2.0+GP)\chg{, applied to the light curve without prior detrending,} and, for a direct baseline comparison, with \chg{the classical two-step pipeline, a 1\,d sliding biweight filter from \wotan\ followed by the standard \tls\ 2.0 search of the flattened light curve (\tls\ 2.0, biweight 1.0\,d).
This pipeline mirrors the rows ``CETRA, biweight 1.0\,d'' and ``\texttt{umbra}, biweight 1.0\,d'' of \citet{Talens2026}.}
To account for the quarterly offsets and drifts across the eight observing quarters of the simulated mission, we normalise each quarter, remove a fourth-order polynomial trend with $3\sigma$ clipping, fit the GP hyperparameters once across all quarters, and apply an independent state-space filter and mean to each quarter during the search.
As in \citet{Talens2026}, we search trial periods from 5\,d up to the full two-year span and bound the stellar mass and radius for the duration grid to within $\pm20\%$ of their catalogue values, extending the minimum duration to impact parameters up to $b=0.9$.
\chg{Also as in \citet{Talens2026}, a planet counts as recovered if the highest peak of the periodogram lies at the injected period, or at half, twice, or three times that period, to within half a transit duration accumulated over the observed transits.
For planets of the outer sample with one or two transits, a recovered transit time within half a transit duration of an injected transit also counts as a recovery.
No detection threshold is applied.}

\begin{table}
  \caption{\chg{Fraction of recovered planets on the 2000 simulated two-year, 600\,s cadence PLATO light curves} of \citet{Talens2026}.}
  \label{tab:talens}
  \centering
  \begin{tabular}{lrrr}
    \toprule
    Method & Inner & Outer & Joint \\
    \midrule
    \multicolumn{4}{l}{\chgnew{This work}} \\
    \tls\ \chgnew{2.0+GP} & 70.9\chg{\%} & 54.5\chg{\%} & 62.7\chg{\%} \\
    \tls\ 2.0, biweight 1.0\,d & 64.8\chg{\%} & 35.6\chg{\%} & 50.2\chg{\%} \\
    \midrule
    \multicolumn{4}{l}{\chgnew{\citet{Talens2026}}} \\
    \texttt{nuance} & 68.7\chg{\%} & 53.8\chg{\%} & 61.2\chg{\%} \\
    CETRA, best Huber spline & 65.5\chg{\%} & 46.1\chg{\%} & 55.0\chg{\%} \\
    \texttt{umbra}, best Huber spline & 66.3\chg{\%} & 50.5\chg{\%} & 57.7\chg{\%} \\
    \texttt{umbra}, Lowess 2.0\,d & -- & 51.7\chg{\%} & -- \\
    CETRA, biweight 1.0\,d & -- & 40.5\chg{\%} & -- \\
    \texttt{umbra}, biweight 1.0\,d & -- & 45.8\chg{\%} & -- \\
    CETRA, six Huber splines & 69.6\chg{\%} & 56.1\chg{\%} & 62.6\chg{\%} \\
    \texttt{umbra}, six Huber splines & 71.6\chg{\%} & 59.7\chg{\%} & 65.5\chg{\%} \\
    \bottomrule
  \end{tabular}
  \tablefoot{\chg{Of} 2000 planets per sample (binomial uncertainty 1.1\%\chg{, and 0.8\% for the joint sample of 4000}).
\chg{\tls\ \chgnew{2.0+GP} applies simultaneous GP detrending to the light curves without prior detrending.
\tls\ 2.0, biweight 1.0\,d, is \wotan\ biweight detrending with a 1\,d window, followed by the standard \tls\ 2.0 search.}
\chg{The rows with the} best Huber spline \chg{use} the best window for each column (CETRA 1.0, 1.4, \chg{and} 1.0\,d\chg{,} \texttt{umbra} 1.2, 1.4, \chg{and} 1.4\,d\chg{, for the inner, outer, and joint samples}).
\chg{The rows with} six Huber splines \chg{give the} union of the best six windows for each column.
Values from Tables A.1 and A.2 of \citet{Talens2026}.}
\end{table}

Table~\ref{tab:talens} compares the resulting recovery rates against those reported by \citet{Talens2026}.
Across the joint sample of 4000 planets, \tls\ 2.0+GP recovers 62.7\% of all injected signals (70.9\% in the inner sample and 54.5\% in the outer sample), outperforming every single-configuration method in the benchmark, including \texttt{nuance} (61.2\% joint\chg{,} 68.7\% inner\chg{,} and 53.8\% outer) as well as CETRA (55.0\% joint\chg{,} 65.5\% inner\chg{,} and 46.1\% outer) and \texttt{umbra} (57.7\% joint\chg{,} 66.3\% inner\chg{,} and 50.5\% outer) with their best single Huber-spline filters.
Only when CETRA or \texttt{umbra} combine searches across six separate Huber-spline filter windows do they match or slightly exceed our single-pass recovery (62.6\% for CETRA and 65.5\% for \texttt{umbra}).
Compared to biweight detrending followed by \tls\ 2.0 (50.2\% joint\chg{,} 64.8\% inner\chg{,} and 35.6\% outer), simultaneous GP detrending increases the recovery rate by 6.1 percentage points in the inner sample and 18.9 percentage points in the outer sample.

\begin{figure}
  \centering
  \includegraphics[width=\columnwidth]{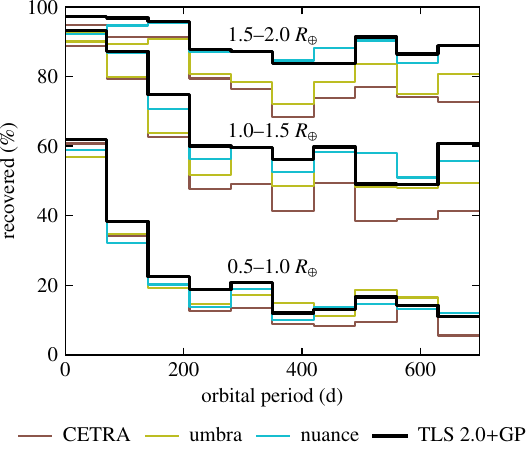}
  \caption{Recovery against the orbital period for the joint sample of \citet{Talens2026} (4000 planets) in 70\,d bins and three bins of planet radius (labelled).
\chg{The coloured lines show} CETRA and \texttt{umbra} with their best Huber spline windows and \texttt{nuance} with the SHO kernel, digitised from Fig.~15 of \citet{Talens2026}\chg{, and the black lines}
\tls\ 2.0+GP.
Each bin holds about 100--220 planets, so that differences of 3--5 points in a single bin are within the counting uncertainty.}
  \label{fig:talens_period}
\end{figure}

Figure~\ref{fig:talens_period} shows how these recoveries vary with orbital period and planet radius across the joint sample.
For super-Earths of $1.5$--$2\,R_\oplus$ at periods beyond 210\,d, \tls\ 2.0+GP and \texttt{nuance} recover 84--91\% of the planets, compared to 68--84\% for single-window CETRA and \texttt{umbra}.
For Earth-sized planets ($1$--$1.5\,R_\oplus$), \tls\ 2.0+GP leads at periods below 210\,d and matches \texttt{nuance} at longer periods, while all four algorithms perform comparably for sub-Earths ($0.5$--$1\,R_\oplus$).

\section{Computational speed}\label{sec:speed}

\begin{figure}
  \centering
  \includegraphics[width=\columnwidth]{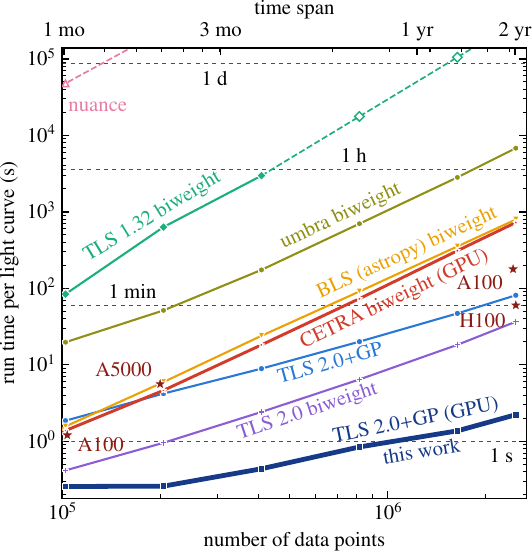}
  \caption{Runtime per light curve versus the number of data points $N$ (\chg{top axis, the} time span at 25\,s cadence) for a synthetic PLATO light curve on a single core of an AMD Ryzen 9 7950X CPU and on an NVIDIA RTX\,5060 GPU (where \tls\ 2.0+GP (GPU) uses multiple CPU cores to keep the GPU fed).
Filled markers and solid lines show measured runtimes\chg{.
Open} markers and dashed lines show $\mathcal{O}(N^2)$ extrapolations.
Dark red stars indicate literature timings for CETRA on A5000, A100, and H100 GPUs \citep{Smith2025,Talens2026}.
\chg{At the 600\,s cadence of most PLATO targets, a two-year light curve has about $10^5$ points, at the left edge of the figure.}}
  \label{fig:scaling}
\end{figure}

Figure~\ref{fig:scaling} shows the runtime as a function of the number of data points $N$ on a synthetic PLATO light curve at 25\,s cadence, spanning from one month ($10^5$ points) to two years ($2.5\times10^6$ points) across eight quarters \citep{Talens2026}.
All period searches scale asymptotically as $\mathcal{O}(N^2)$ in their period-folding step, because both the number of trial periods and the cost per fold grow linearly with $N$, whereas our binned hyperparameter fit and single-transit evaluations grow only as $\mathcal{O}(N)$.
To achieve the same fast scaling in white-noise searches on detrended data, \tls\ 2.0 precomputes the single-transit inner products once on the duration and epoch grid and sums them across trial periods, just as in Eq.~(\ref{eq:fold}).

On a single CPU core, \tls\ 2.0+GP (including the hyperparameter fit and flare clipping) requires \chg{81\,s} for the full two-year light curve of $2.5\times10^6$ points.
Over the same data, biweight detrending followed by \tls\ 2.0 takes \chg{37\,s (3.8\,s} on 16 cores), and biweight detrending followed by \texttt{astropy} BLS \chgnew{\citep{Astropy2022}} takes 13\,min.
All other CPU codes are orders of magnitude slower\chg{.
At} $4.1\times10^5$ points (four months of data), \texttt{umbra} requires 2.9\,min and \tls\ 1.32 requires 50\,min.
For the full two years, \texttt{umbra} requires 1.9\,h (measured), and \tls\ 1.32 extrapolates to 3.5\,d \chgnew{(a factor of about 8000 over \tls\ 2.0, as the speedup grows with the number of data points beyond the mixed benchmark of Sect.~\ref{sec:tls2})}.
\texttt{nuance} requires 2.7\,h for just $5.1\times10^4$ points (two weeks of data), which is $10^4$ times slower than \tls\ 2.0+GP (0.9\,s) and extrapolates to 2.5\,yr for a two-year light curve.
\chg{With} multiple CPU threads, the two-year runtime \chg{of} \tls\ 2.0+GP \chg{drops} from \chg{81\,s} on one core to \chg{51, 29, 18, and 13\,s} on 2, 4, 8, and 16 cores\chg{, a factor of 6.3 on 16 cores}.

On a consumer GPU (NVIDIA RTX\,5060, using multiple CPU threads to keep the GPU fed), \tls\ 2.0+GP completes the two-year light curve in 2.2--2.7\,s (depending on the period grid and the number of CPU cores), of which the hyperparameter fit with flare clipping takes 1.2--1.6\,s and the transit search 0.6--1.5\,s.
On the same GPU and trial period and duration grids, CETRA (version 1.04\chg{,} \citealt{Smith2025}) requires 12\,min (725\,s), about 260 times longer than \tls\ 2.0+GP.
Even when CETRA's default mid-transit time step is coarsened by an order of magnitude to 150\,s, it remains more than 100 times slower than our method on the light curves of Sect.~\ref{sec:talens}.

\subsection{PLATO survey runtime}\label{sec:survey}

The first long-pointing field of PLATO \chg{contains} about $2.2\times10^5$ target stars \citep{Montalto2026}\chgnew{, of which 182\,581 lie in the nominal footprint \citep{Nascimbeni2026}}\chg{.
Most of them} will be observed at 600\,s cadence\chgnew{, with at least 10\% of the faint sample at 50\,s} and about $2\times10^4$ bright stars at 25\,s cadence \chgnew{\citep{Rauer2025}}.
\chgnew{For a survey-wide transit search, we bin the 25\,s and 50\,s light curves to a common 600\,s cadence, assuming one search at 600\,s per star.
With the 25\,s data binned to 150, 300, or 600\,s, CETRA and \texttt{umbra} recovered the same planets in the benchmark of \citet{Talens2026}, and transits of one hour or longer remain well resolved in 600\,s bins.}
\chg{At 600\,s, a two-year light curve has about $1.05\times10^5$ points, as many as one month at the 25\,s cadence of Fig.~\ref{fig:scaling}.}
Running 14--16 searches concurrently on a single RTX\,5060 GPU and its host's 16 CPU cores, \tls\ 2.0+GP requires 0.28\,s per two-year light curve at 600\,s cadence (half of the fits on the GPU and half on the CPU, with NVIDIA's Multi-Process Service\chg{, or} 0.32\,s with all fits on the CPU).
\chg{For the first year of data at 600\,s, we take the runtime to lie between half and all of the measured two-year value, that is, 0.14--0.28\,s per light curve.}
Searching the entire first year of PLATO observations \chgnew{for all 182\,581 stars in the nominal footprint at 600\,s} would therefore take less than a day (\chgnew{7--14}\,h) on a single consumer GPU, or a few hours (\chgnew{2--6} GPU hours) on a data-centre H100 GPU.

\chgnew{Computational speed for transit searches with PLATO matters both at the start of the mission and towards the end of the long-pointing fields.
At the beginning, PLATO will already collect data during its $<90$\,d commissioning phase.
Although the main goal of the commissioning phase is the instrument calibration \citep{Heller2026cPIC}, some of its data could be useful for early science with PLATO.
During this early phase and not before the end of the first quarter (the duration of which is yet unknown), the Exoplanet Analysis System (EAS) and Stellar Analysis System (SAS) pipelines of PLATO will not yet run nominally on PLATO data, at a time when the scientific community and the public will be eagerly awaiting the first results of PLATO.
This leaves a gap for algorithms that can handle both stellar activity and transit searches swiftly, homogeneously, and in a physically plausible manner.}

\chgnew{Towards the end of the nominal observations of a long-pointing field, which will last at least two years \citep{Nascimbeni2026}, computational speed will become important for another reason.
By then, PLATO will have accumulated enormous amounts of data, and the EAS and SAS will reanalyse the complete light curves from scratch at the beginning of each new quarter.
The runtimes of these analyses will grow from quarter to quarter.}

\chgnew{The EAS of PLATO currently uses CETRA \citep{Talens2026}.}
\chg{We therefore measured} \chgnew{\tls\ 2.0+GP and CETRA} \chg{on the first 30\,d (one month, 4310 points) and the first 91\,d (one \chgnew{nominal} quarter, 12\,785 points) of \chgnew{a subset of} 448 \chgnew{consecutive} injected 600\,s light curves of Sect.~\ref{sec:talens} \chgnew{(indices 1000--1447 of the outer sample, chosen as a common multiple of the 1, 4, 8, 14, and 16 concurrent workers)}, on the same RTX\,5060 and its 16 CPU cores.
Both codes searched the same trial periods and durations, those of the \tls\ 2.0+GP search of each light curve in the setting of Sect.~\ref{sec:talens}.
CETRA ran after a 0.5\,d biweight filter, with 1, 4, or 8 searches at a time, and \tls\ 2.0+GP with 14 or 16.}

\chg{In its fastest configuration, \tls\ 2.0+GP requires 0.011\,s per light curve for one month and 0.021\,s for one quarter, compared with 0.087\,s and 0.85\,s for CETRA, which is 8 and 40 times longer.
For the \chgnew{182\,581} \chgnew{stars} of the target PLATO Input Catalogue \citep{Montalto2026} \chgnew{in the nominal footprint \citep{Nascimbeni2026}, with the 25\,s and 50\,s light curves binned to 600\,s as above,} one month of data thus takes \chgnew{0.6}\,h with \tls\ 2.0+GP and \chgnew{4.4}\,h with CETRA, and one quarter takes \chgnew{1.1}\,h and \chgnew{43}\,h (\chgnew{1.8}\,d), respectively, on a single consumer GPU.}

\section{Discussion}\label{sec:discussion}

Simultaneous transit and noise modelling has historically faced a trade-off between sensitivity and speed\chg{.
Either} the noise model was too restrictive to improve \chg{much} upon standard detrending \citep{Kovacs2016,Taaki2020,Taaki2025}, or the computational cost of evaluating a flexible Gaussian process at every trial transit restricted the method to small samples \citep{Garcia2024,Talens2026}.
By combining \texttt{celerite}-type GP kernels with \chg{\chgnew{an} explicit \chgnew{formula} for the} post-transit tails, \tls\ 2.0+GP \chg{overcomes} this trade-off.
A single pass of our search recovers more planets on the PLATO benchmark than any single configuration of \texttt{nuance}, CETRA, or \texttt{umbra}, \chgnew{matches the six-window union of CETRA, and approaches that of \texttt{umbra},} without requiring multiple searches or manual window tuning.

\chg{The stars of the PLATO benchmark are solar-like and much quieter than young stars, yet their variability is comparable to or larger than the depths of the injected transits\chgnew{ of planets with radii of $0.5$--$2\,R_\oplus$} (Sect.~\ref{sec:talens}).
On these stars, marginalising over the variability recovers 6.1 percentage points more planets than biweight detrending in the inner sample and 18.9 points more in the outer sample.
The gain grows with the transit duration.
At a 1\% false-alarm rate, it amounts to 7--22 percentage points for transits longer than 9\,h.
For transits shorter than 3\,h, there is no gain (0 to $-5$ percentage points), as a 1\,d biweight filter barely affects such short transits.}
These gains should be even more pronounced for young, active stars, whose rapid spot modulations vary on timescales comparable to the transit duration itself \citep{Garcia2024}.
Whereas conventional filters must adopt short, flexible windows that \chg{absorb} part of the transit depth, joint GP modelling adapts to the stellar rotation period and preserves the transit shape\chg{, an application that} we investigate in a companion paper.

\chg{Our} approach has two main limitations.
\chg{The} noise model assumes that the stellar variability is stationary over each filtered segment and well described by the chosen kernel\chg{.
A} poorly matched kernel (such as a spline kernel applied to quasi-periodic stellar rotation) reduces sensitivity.
\chg{The periodogram statistic also} sums $\dchi$ across individual transits\chg{, so} a single unclipped negative outlier can produce a false peak at long trial periods where only two or three transits fall within the observing baseline\chg{.
Regularising} the weight of individual data points or single transits is a promising avenue for future work.

\section{Conclusions}\label{sec:conclusions}

We have introduced \tls\ 2.0, which accelerates the standard Transit Least Squares algorithm by a factor of \chg{about 40 on one CPU core and 90 on eight cores,} and incorporates a simultaneous Gaussian process transit search (\tls\ 2.0+GP) that marginalises over stellar variability instead of removing it beforehand.
By combining \texttt{celerite}-type GP kernels (damped harmonic oscillators) with \chg{an explicit formula for} the post-transit tails, each trial transit is evaluated using only its in-transit points, making the marginalised search as fast as a conventional white-noise search.

On the public PLATO benchmark of \citet{Talens2026}, \tls\ 2.0+GP recovers 62.7\% of the 4000 injected planets (70.9\% in the inner sample and 54.5\% in the outer sample), \chg{more than} every single-configuration search tested by \citet{Talens2026} and \chg{more than} biweight detrending followed by \tls\ 2.0\chg{,} both without a threshold (50.2\% joint) and at a 1\% empirical false-alarm rate (60.8\% versus 51.2\% inner, and 34.6\% versus 22.3\% outer).

A complete analysis of a two-year, 25\,s cadence PLATO light curve ($2.5\times10^6$ points), including the hyperparameter fit and flare clipping, takes \chg{81\,s} on a single CPU core, \chg{13\,s} on 16 cores, and \chgnew{about 2.5\,s} on a consumer GPU\chg{.}
Both the CPU and GPU implementations are publicly available in the \tls\ 2.0 package.
\chg{With the GPU search, the} entire first year of PLATO observations \chgnew{from the first long-pointing field} \chg{can be} searched in less than a day on one consumer GPU, or in a few hours on one data-centre GPU.

\section*{\chgnew{Data availability}}
\chgnew{Both the CPU and GPU implementations of \tls\ 2.0 and \tls\ 2.0+GP are publicly available at \url{https://github.com/hippke/tls}.
The simulated PLATO light curves used in Sects.~\ref{sec:sensitivity} and~\ref{sec:speed} are publicly available from \citet{Talens2026data}.}

\section*{\chgnew{AI disclosure}}
\chgnew{Artificial intelligence (AI) was used to write part of the code (Anthropic Claude Opus 5.5, Fable 5.1, and OpenAI Astra 6.0) and to draft some of the text (Google Gemini Argon 4.0).}

\begin{acknowledgements}
\chgnew{R.~Heller acknowledges support from the German Aerospace Center (Deutsches Zentrum f{\"u}r Luft- und Raumfahrt) under PLATO Data Center grants 50OO1501 and 50OP1902.}
\end{acknowledgements}

\bibliographystyle{aa}
\bibliography{refs}

\begin{appendix}

\section{State-space kernel and Kalman whitening}\label{app:kernel}

Our default rotation kernel combines a constant offset (with a diffuse prior) and three damped simple harmonic oscillators \citep[SHO\chg{,}][]{ForemanMackey2017}\chg{, namely} two periodic terms at the stellar rotation period $P_\mathrm{rot}$ and its first harmonic $P_\mathrm{rot}/2$ (with quality factors $1/2 + Q_0 + \Delta Q$ and $1/2 + Q_0$, and variance ratio $f$), and one non-periodic term ($Q = 1/\sqrt{2}$ and timescale $\rho$) to capture slower variations.
Together with the overall amplitude $\sigma$, the non-periodic variance $\sigma_\mathrm{slow}^2$, and a white-noise jitter term $\sigma_\mathrm{jit}$ added in quadrature to the photometric uncertainties, the noise model has eight hyperparameters and a state vector of dimension $d = 7$.
\chg{Each state-space component is discretised exactly at the observed timestamps, so} data gaps and irregular sampling require no special treatment.

To evaluate the inner products in Eq.~(\ref{eq:dchi2}), the Kalman filter computes the normalised innovations $\vect{e} = \vect{L}^{-1}\vect{y}$, where $\vect{C} = \vect{L}\vect{L}\T$ is the Cholesky factorisation implied by sequential conditioning \citep{Hartikainen2010}, so that $\vect{s}\T\vect{C}^{-1}\vect{y} = (\vect{L}^{-1}\vect{s})\T\vect{e}$.
Precomputing the filter gains depends only on the timestamps and uncertainties and costs $\mathcal{O}(N d^3)$ operations, after which whitening any vector requires $\mathcal{O}(N d^2)$ operations.
For flare clipping and for visualising the GP trend, we compute the posterior mean of the baseline using a Rauch--Tung--Striebel smoother \citep{Rauch1965}\chg{, the second pass backwards in time that improves each state estimate with the later data (Sect.~\ref{sec:fit}).
The} transit search itself never evaluates this baseline.

\section{\chg{Explicit formula for the} post-transit tails}\label{app:tails}

For a single trial transit that ends at data index $m$, the whitened transit template at all subsequent indices $k > m$ is governed solely by the filter state $\vect{x}_m$ at the end of the transit\chg{, namely} $(\vect{L}^{-1}\vect{s})_k = \vect{g}_k\T\vect{x}_m$, where the vectors $\vect{g}_k$ depend only on the observation times and uncertainties.
Consequently, the contributions of all post-transit points ($k > m$) to the two inner products in Eq.~(\ref{eq:dchi2}) collapse into a quadratic and a linear form in $\vect{x}_m$\chg{,}
\begin{equation}
  \sum_{k>m} (\vect{L}^{-1}\vect{s})_k^2 = \vect{x}_m\T \vect{W}_m \vect{x}_m, \qquad
  \sum_{k>m} (\vect{L}^{-1}\vect{s})_k\, e_k = \vect{w}_m\T\vect{x}_m .
\end{equation}
Here the matrices $\vect{W}_m$ and vectors $\vect{w}_m$ obey the backward recursions $\vect{W}_m = \vect{g}_{m+1}\vect{g}_{m+1}\T + \vect{F}_{m+1}\T\vect{W}_{m+1}\vect{F}_{m+1}$ and $\vect{w}_m = e_{m+1}\vect{g}_{m+1} + \vect{F}_{m+1}\T\vect{w}_{m+1}$, where $\vect{F}$ is the closed-loop transition matrix of the Kalman filter.
A single backward pass over the light curve\chg{, from the last data point to the first,} precomputes $\vect{W}_m$ and $\vect{w}_m$ for all $m$ in $\mathcal{O}(N d^3)$ operations.
Evaluating a single transit of $n$ in-transit points at any trial epoch and duration then costs only $\mathcal{O}(n d^2)$ instead of $\mathcal{O}(N d^2)$ operations, reducing the total cost across all $N_{t_\mathrm{c}} \propto N$ trial epochs and $N_D$ durations from $\mathcal{O}(N^2)$ to $\mathcal{O}(N_{t_\mathrm{c}} N_D\, n\, d^2) = \mathcal{O}(N)$.
This \chg{reduction} is exact, agreeing with dense matrix evaluation to within $10^{-14}$.

\end{appendix}

\end{document}